\documentclass[aps,pra,10pt,onecolumn,notitlepage,nofootinbib,superscriptaddress]{revtex4-2}

\usepackage[T1]{fontenc}
\usepackage[utf8]{inputenc}
\usepackage{lmodern}
\usepackage{amsmath,amssymb,mathtools,bm}
\usepackage{amsthm}
\usepackage{microtype}
\usepackage{hyperref}
\usepackage{xcolor}
\usepackage{orcidlink}

\hypersetup{
  colorlinks=true,
  linkcolor=blue!55!black,
  citecolor=blue!55!black,
  urlcolor=blue!55!black
}

\newtheorem{theorem}{Theorem}
\newtheorem{proposition}[theorem]{Proposition}
\newtheorem{lemma}[theorem]{Lemma}
\newtheorem{corollary}[theorem]{Corollary}
\theoremstyle{definition}

\renewenvironment{proof}[1][\proofname]
  {\par\noindent\textit{#1.}\ \ignorespaces}
  {\unskip\nobreak\hfill\(\square\)\par\smallskip}

\newcommand{\Herm}{\operatorname{Herm}}
\newcommand{\Tr}{\operatorname{Tr}}
\newcommand{\supp}{\operatorname{supp}}
\newcommand{\im}{\operatorname{im}}
\newcommand{\id}{\operatorname{id}}
\newcommand{\R}{\mathbb{R}}
\newcommand{\C}{\mathbb{C}}
\newcommand{\Z}{\mathbb{Z}}
\newcommand{\U}{\mathrm{U}}
\newcommand{\diag}{\mathrm{diag}}
\newcommand{\cX}{\mathcal{X}}

\begin{document}

\title{Multipath Interference of Every Finite Order with Commuting Arm Controls}

\author{Jo\~ao V. R. Alencar\,\orcidlink{0009-0008-3042-5807}}
\email{joaoalencar@alu.ufc.br}
\affiliation{Department of Teleinformatics Engineering, Federal University of Cear\'a (UFC), Fortaleza, CE, 60440-900, Brazil}

\author{Allan R. P. Moreira\,\orcidlink{0000-0002-6535-493X}}
\email{allan.moreira@fisica.ufc.br}
\affiliation{Secretaria da Educa\c{c}\~ao do Cear\'a (SEDUC), Coordenadoria Regional de Desenvolvimento da Educa\c{c}\~ao (CREDE 9), Horizonte, Cear\'a, 62880-384, Brazil}
\affiliation{Postgraduate Program in Electrical and Computer Engineering, Federal University of Cear\'a, Sobral, Cear\'a, 62010-560, Brazil}

\author{Jo\~ao B. R. Silva\,\orcidlink{0000-0002-4004-0926}}
\email{joaobrs@ufc.br}
\affiliation{Department of Teleinformatics Engineering, Federal University of Cear\'a (UFC), Fortaleza, CE, 60440-900, Brazil}

\begin{abstract}
Exact quantum two-path faces are compatible with Sorkin interference of every finite order under commuting arm controls. Motivated by relativity of simultaneity, we construct a family of finite-dimensional probabilistic models with branch-local phase controls and positive complemented slit filters. Restriction to any subset of paths recovers the corresponding smaller model, including its higher-order interference sectors. For every finite $m\ge3$, any interferometer in the family with at least $m$ paths admits a fixed preparation and effect yielding $I_m(\bm\theta)=\tfrac12\cos(q\cdot\bm\theta)$ with a common normalization across all masks. The models admit regional absorption instruments with marginal no-signaling and a composite-system extension containing quantum entanglement. For three or more paths, there exists a reversible channel implementing a given unitary conjugation on the quantum shadow of every state if and only if the unitary permutes the paths up to phases.
\end{abstract}
\maketitle
\raggedbottom

\section{Introduction}

In a quantum interferometer, opening three paths produces no probability term beyond those already present with one or two paths open. Sorkin's hierarchy makes this property precise through inclusion--exclusion of the masked probabilities \cite{Sorkin1994,Ududec2011}. Why this hierarchy stops at second order remains a question for reconstructions of quantum theory, as well as a target of experiments \cite{Sinha2010,Kauten2017,SinhaGhosh2025}. Here the masks are fixed linear filters on a single system, and all probabilities refer to a common preparation ensemble. This specification matters when comparing the hierarchy with protocols involving several particles, nonlinear interactions, or changes to the propagation problem \cite{PleinertEtAl2020,RozemaEtAl2021,Namdar2023,Sawant2014}.

Higher-order interference is compatible with several proposed extensions of quantum theory. Density cubes recover qubits at two levels and introduce third-order coherence at three levels \cite{Dakic2014}. Density hypercubes provide a categorical model with interference through fourth order and a quantum subtheory \cite{GogiosoScandolo2019,HeffordGogioso2021}. Lee and Selby showed that apparent all-order interference in quartic quantum theory can depend on ambiguity in the operational definition of the restricted experiments \cite{LeeSelby2017}. Hefford obtained unbounded orders from iterated completely positive map (CPM) constructions with explicit slit probabilities \cite{HeffordMRes}. Reconstruction results approach the question from the other direction. Barnum, M\"uller, and Ududec use absence of higher-order interference as a single-system postulate \cite{BarnumMullerUdudec2014}; Barnum, Lee, Scandolo, and Selby derive it from a stronger package of purity principles \cite{BarnumLeeScandoloSelby2017}.

A different route begins with spacetime. Operations on spacelike separated interferometer arms must give the same detector predictions when their temporal order is reversed. Garner, M\"uller, and Dahlsten formalize this requirement as commutativity of the corresponding arm-operation groups \cite{GarnerMullerDahlsten2017}. Within their generalized Bloch-ball setting, preparation and transitivity assumptions, together with a relational condition on the two arm groups, restrict the possibilities to the complex qubit, the real qubit, and the classical bit. Replacing equality of the arm groups by an isomorphism condition also permits the quaternionic qubit. Their result raises a natural multipath question. Once every pair of paths is exactly complex quantum, does commuting control on separate arms prevent genuinely higher-order interference?

We give an explicit negative answer. For every finite path set, we construct a state cone and its full effect interval, with positive complemented filters that agree under successive path restriction. Each one- and two-path face is exactly quantum, including ordinary quantum channels after filtering to that face. The declared arm controls obey branch locality, commute with one another and with the filters, and treat a common phase as gauge. Yet the same family has a witness of every finite Sorkin order $m\ge3$, with amplitude $1/2$. It also admits explicit regional marginals and absorption instruments obeying regional marginal no-signaling, together with an independent-system completion that includes arbitrary quantum entanglement and preserves these operations beside every allowed ancilla. Thus these conditions impose no universal finite bound on interference order. The same construction determines which unitary conjugations of the quantum shadow extend reversibly when the other paths remain open.

Two structures explain the result. Boolean slit filters determine which path subsets are needed to retain a state component. Their M\"obius projectors $Q_I$ isolate components requiring all paths in $I$. Arm phases act within these components through representations of $\U(1)^N/\U(1)_{\rm diag}$. Quantum coherences carry the weights $e_i-e_j$, but this torus admits many other integer weights with zero sum. The construction places such weights in nonzero $Q_I$ sectors for every $|I|\ge3$. This use of representation theory builds on the operational study of phase groups \cite{GarnerEtAl2013,DahlstenGarnerVedral2014} and on Fourier descriptions of rotational correlations beyond quantum theory \cite{AloyEtAl2024}. The connection to interference games \cite{HorvatDakic2021} and to Horvat's recent event-separability proposal \cite{Horvat2026} will help distinguish constraints on ordering from constraints on multipath support.

\section{Filters and interference order}
\label{sec:operational}

For a finite nonempty path set $X$, let $V_X$ be a real finite-dimensional vector space and $C_X$ a closed pointed generating cone. The deterministic effect $u_X$ is strictly positive on $C_X\setminus\{0\}$, so the normalized state space $\Omega_X=\{\omega\in C_X:u_X(\omega)=1\}$ is compact. Subnormalized states have $u_X(\omega)\le1$; the cone includes arbitrary positive multiples of states. We take all normalized states as available preparations and use the unrestricted effect interval
\begin{equation}
 E_X=[0,u_X]=\{e\in C_X^*:u_X-e\in C_X^*\}.
 \label{eq:effects}
\end{equation}
Finite measurements are collections of positive effects summing to $u_X$. These are standard single-system data of a generalized probabilistic theory (GPT) \cite{JanottaHinrichsen2014,Plavala2023}. The single-system theorem needs no tensor product. Appendix~\ref{app:spatial} extends the same models to regional marginal instruments and to independently prepared or correlated systems, including entangled quantum states; Corollary~\ref{cor:completion} states the combined result.

For every $S\subseteq X$, a positive normalization-nonincreasing map $P_S$ represents the slit filter. We require
\begin{equation}
 P_SP_T=P_{S\cap T},\qquad P_X=\id,\qquad P_\varnothing=0.
 \label{eq:filter-algebra}
\end{equation}
The endpoint conditions in Eq.~\eqref{eq:filter-algebra} are separate assumptions. For $I\subseteq X$ with $|I|=m$, define
\begin{equation}
 I_m[e,\omega;I]=\sum_{S\subseteq I}(-1)^{m-|S|}e(P_S\omega).
 \label{eq:sorkin-functional}
\end{equation}
The state, effect, and operations are fixed across masks. In particular, $e(P_S\omega)$ includes the probability of passing the filter; it is not divided by $u_X(P_S\omega)$. In ordinary quantum theory, $P_S\rho=\Pi_S\rho\Pi_S$ with $\Pi_S=\sum_{i\in S}|i\rangle\langle i|$. Each matrix entry in a Born probability involves at most two path labels, so Eq.~\eqref{eq:sorkin-functional} vanishes for every $m\ge3$.

The support information in Eq.~\eqref{eq:filter-algebra} has an exact linear decomposition. For nonempty $I\subseteq X$, the coherence projectors of Lee and Selby \cite{LeeSelbyGrover} take the form
\begin{equation}
 Q_I=\sum_{S\subseteq I}(-1)^{|I|-|S|}P_S.
 \label{eq:mobius-projector}
\end{equation}
\begin{proposition}[M\"obius support decomposition]
\label{prop:mobius}
The maps in Eq.~\eqref{eq:mobius-projector} satisfy
\begin{align}
 P_SQ_I&=\begin{cases}Q_I,&I\subseteq S,\\0,&I\nsubseteq S,\end{cases}
 &Q_IQ_J&=\delta_{IJ}Q_I,\label{eq:mobius-products}\\
 P_S&=\sum_{\emptyset\ne I\subseteq S}Q_I,
 &V_X&=\bigoplus_{\emptyset\ne I\subseteq X}\im Q_I.
 \label{eq:mobius-inversion}
\end{align}
Consequently,
\begin{equation}
 I_{|I|}[e,\omega;I]=e(Q_I\omega).
 \label{eq:sorkin-mobius}
\end{equation}
\end{proposition}
Appendix~\ref{app:mobius} proves the identities. The $Q_I$ are algebraic projectors and need not be positive maps. Their images are support subspaces, not additional cones of physical states. Since $C_X$ spans $V_X$ and Eq.~\eqref{eq:effects} separates vectors, $Q_I\ne0$ is equivalent to the existence of a normalized state and an effect with $e(Q_I\omega)\ne0$. This equivalence uses the stated availability of preparations and effects.

\section{A consistent family of path models}
\label{sec:construction}

\subsection{States and slit filters}

For $N=|X|$, define
\begin{equation}
 V_X=\Herm(\C^X)\oplus
 \bigoplus_{\substack{I\subseteq X\\|I|\ge3}}\ \bigoplus_{a\in I}W_{I,a},
 \qquad W_{I,a}\simeq\R^2.
 \label{eq:VX}
\end{equation}
The index $I$ records the paths needed to retain the extra component, and $a$ distinguishes $|I|$ copies. Including every $a\in I$ makes the phase assignment below covariant under path permutations. Write $\omega=(\rho,w)$ and define
\begin{align}
 g_I(\rho)&=\left(\prod_{i\in I}\rho_{ii}\right)^{1/|I|},\label{eq:geomean}\\
 C_X&=\{(\rho,w):\rho\succeq0,\ \|w_{I,a}\|_2\le g_I(\rho)\ \text{for all }(I,a)\},
 \label{eq:cone}\\
 u_X(\rho,w)&=\Tr\rho,\qquad z_j(\rho,w)=\rho_{jj}.
 \label{eq:path-effects}
\end{align}
We call $\rho$ the quantum shadow of the state; $w$ contains the additional coordinates. The effects $z_j$ in Eq.~\eqref{eq:path-effects} form the which-path measurement. The geometric mean permits an extra coordinate only when every path in its support has nonzero population. It does not require a full-rank shadow. The bounds in Eq.~\eqref{eq:cone} are independent for the different planes. They constrain the available states; all transformations defined below remain linear.

The geometric mean is concave and homogeneous on nonnegative populations. Thus the triangle inequality proves convexity of $C_X$. The cone is closed, pointed, and generating, with interior point $(c\mathbb I,0)$ for $c>0$. Moreover,
\begin{equation}
 \|w_{I,a}\|_2\le g_I(\rho)
 \le\frac1{|I|}\sum_{i\in I}\rho_{ii}
 \le\frac{u_X(\omega)}{|I|}.
 \label{eq:amgm-bound}
\end{equation}
Hence $u_X$ is strictly positive and the normalized base is compact. Details are given in Appendix~\ref{app:cone}.

Define the filters by
\begin{equation}
 P_S(\rho,w)=\left(\Pi_S\rho\Pi_S,
 \{\mathbf1_{I\subseteq S}w_{I,a}\}_{I,a}\right).
 \label{eq:filters}
\end{equation}
A retained plane has the same populations in its bound; all other planes are set to zero. Therefore $P_S$ is positive, $u_XP_S\le u_X$, and the Boolean law \eqref{eq:filter-algebra} holds.

\begin{proposition}[Complemented physical filters]
\label{prop:filters}
The filters are neutral: for $\omega\in C_X$, equality $u_X(P_S\omega)=u_X(\omega)$ implies $P_S\omega=\omega$. Their positive images are exposed faces,
\begin{equation}
 P_SC_X=\{\omega\in C_X:\sum_{j\notin S}z_j(\omega)=0\},
 \label{eq:exposed-face}
\end{equation}
and they satisfy primal and dual complementarity,
\begin{equation}
 \im_+P_S=\ker_+P_{S^c},\qquad
 \im_+P_S^*=\ker_+P_{S^c}^*.
 \label{eq:complementarity}
\end{equation}
Here $\im_+$ and $\ker_+$ denote image and kernel restricted to the relevant positive cone.
\end{proposition}
For a positive matrix, $\rho_{jj}=0$ forces its $j$th row and column to vanish. Equation~\eqref{eq:cone} then kills every extra plane whose support contains $j$. This proves neutrality, Eq.~\eqref{eq:exposed-face}, and primal complementarity. The dual statement requires a boundary argument, proved in Appendix~\ref{app:filters}.

The pair $\{P_S,P_{S^c}\}$ is a physical two-outcome instrument in the single-system model: both maps are positive and $u_X(P_S+P_{S^c})=u_X$. Its unconditioned map is a dephasing operation. Complementarity does not assert $P_S+P_{S^c}=\id$, nor does it require $\id-P_S$ to be positive.

For these filters, the support decomposition is explicit. Singleton sectors are the diagonal quantum entries; pair sectors are the real and imaginary parts of $\rho_{ij}$; and
\begin{equation}
 \im Q_I=\bigoplus_{a\in I}W_{I,a}\qquad(|I|\ge3).
 \label{eq:higher-Q}
\end{equation}
In particular, every higher-support subspace is nonzero. For $|I|\ge2$, $u_XQ_I=0$, so $\im Q_I\cap C_X=\{0\}$. The extra coordinates occur as components of normalized states, as the witness in Sec.~\ref{sec:main} will demonstrate.

\subsection{Restriction and exact quantum faces}
\label{sec:twopath}

Let $Y\subseteq X$. Zero extension defines an injection $\iota_Y^X:V_Y\to V_X$, and compression defines $r_Y^X:V_X\to V_Y$, with
\begin{equation}
 \iota_Y^Xr_Y^X=P_Y,\qquad r_Y^X\iota_Y^X=\id_{V_Y},\qquad
 r_Z^Yr_Y^X=r_Z^X\quad(Z\subseteq Y\subseteq X).
 \label{eq:restriction}
\end{equation}
The cone satisfies $r_Y^XC_X=C_Y$. Every effect $e_Y\in E_Y$ extends to $E_X$ as $e_Yr_Y^X$, because $u_Yr_Y^X\le u_X$, and restriction of any effect in $E_X$ lies in $E_Y$. Thus closing a fourth path recovers the entire three-path model, including its three-path planes. More generally, every sector supported in $Y$ survives restriction to $Y$. In the determinantal construction of Ref.~\cite{CompanionCausal}, the extension to $N$ paths already gives an $N$th-order witness for each $N\ge3$, but every proper mask removes its entire additional sector. Compression is subnormalized. Appendix~\ref{app:spatial} constructs the deterministic regional marginal by assigning the population outside the region to vacuum. For $Y=\varnothing$ use $V_Y=C_Y=\{0\}$.

If $|S|\le2$, all additional coordinates disappear and
\begin{equation}
 P_SC_X\simeq\{\rho_S\succeq0\},\qquad
 E_X|_{P_SV_X}\simeq\{E_S:0\preceq E_S\preceq\mathbb I_S\}.
 \label{eq:quantum-faces}
\end{equation}
Every normalized one- or two-path experiment therefore has exactly the complex-quantum state and effect spaces. Quantum channels on these faces are also available. For a completely positive trace-preserving map $\Phi$ on $\Herm(\C^S)$, $|S|\le2$, declare
\begin{equation}
 \widehat\Phi_S(\rho,w)
 =\left(\jmath_S\Phi(\jmath_S^\dagger\rho\jmath_S)\jmath_S^\dagger,0\right)
 \label{eq:filtered-channel}
\end{equation}
to be a physical operation, where $\jmath_S:\C^S\hookrightarrow\C^X$ is the Hilbert-space inclusion. It is positive and has success probability $\Tr(\Pi_S\rho)$. On the filtered face it implements $\Phi$ with unit probability. Quantum instruments on that face are defined in the same way, with $P_{S^c}$ completing the instrument on $V_X$.

With other paths open, the reversible extensions of quantum dynamics are more restricted. Write $\pi(\rho,w)=\rho$ for the quantum shadow.
\begin{proposition}[Reversible extensions of unitary conjugations]
\label{prop:monomial}
For $|X|\ge3$ and $U$ unitary on $\C^X$, there exists a reversible channel $T$ on $C_X$ satisfying $\pi T(\rho,w)=U\rho U^\dagger$ for every state if and only if $U$ is monomial in the path basis, that is, a permutation matrix times a diagonal unitary.
\end{proposition}
In particular, a Hadamard gate is available on a filtered pair, but its direct sum with the identity on the remaining paths has no such reversible extension. Appendix~\ref{app:lifts} proves the proposition.

Path relabellings act by $\rho\mapsto U_\pi\rho U_\pi^\dagger$ and $w_{I,a}\mapsto w_{\pi(I),\pi(a)}$. They preserve the cone and intertwine the filters and restriction maps. Together with the phase controls below, the filtered quantum instruments, preparations, and measurements, these operations define the model. We allow finite sequential composition, classical randomization, and coarse-graining of instruments. Preparations and final measurements can be performed jointly on the path system. The designation of an operation as an arm control is specified separately; branch locality is a requirement on those controls, not a rule assigning every cone-preserving map to an arm.

\section{Branch-local phase controls and ordering}
\label{sec:relativity}

For $I\subseteq X$, $m=|I|\ge3$, and $a\in I$, choose the integer vector
\begin{equation}
 q_j^{I,a}=\begin{cases}
 -(m-1),&j=a,\\
 1,&j\in I\setminus\{a\},\\
 0,&j\notin I.
 \end{cases}
 \qquad \sum_jq_j^{I,a}=0.
 \label{eq:charges}
\end{equation}
With $\theta_j\in\R/2\pi\Z$, define
\begin{align}
 T_{\bm\theta}(\rho,w)&=
 \left(D_{\bm\theta}\rho D_{\bm\theta}^\dagger,
 \{R(q^{I,a}\cdot\bm\theta)w_{I,a}\}_{I,a}\right),
 \label{eq:phase-action}\\
 D_{\bm\theta}&=\diag(e^{i\theta_1},\ldots,e^{i\theta_N}),\qquad
 R(\phi)=\begin{pmatrix}\cos\phi&-\sin\phi\\\sin\phi&\cos\phi\end{pmatrix}.
 \nonumber
\end{align}
These maps preserve the populations, the plane norms, and $u_X$, and have inverse $T_{-\bm\theta}$. Integer charges ensure $2\pi$ periodicity in every arm. They form the declared reversible phase-control group. Other reversible operations exist on the quantum two-path systems, and the cone can have additional automorphisms; neither is being identified with this control group.

A common phase acts trivially, since the charges sum to zero and $D_{\alpha\mathbf1}$ is scalar. Conversely, if $T_{\bm\theta}=\id$ for $N\ge2$, its action on the quantum entries $\rho_{ij}$ requires $e^{i(\theta_i-\theta_j)}=1$ for all pairs. The effective control group is therefore exactly
\begin{equation}
 G_N=\U(1)^N/\U(1)_{\rm diag}\simeq\U(1)^{N-1}.
 \label{eq:control-torus}
\end{equation}
On a two-path face $\{i,j\}$ it reduces to the standard relative qubit phase: a phase $\alpha$ on $i$ has the same action as $-\alpha$ on $j$.

Let $T_j(\alpha)=T_{\alpha e_j}$, where $e_j$ is the $j$th standard basis vector of $\R^N$. The cone directly enforces branch locality \cite{DahlstenGarnerVedral2014},
\begin{equation}
 z_j(\omega)=0\quad\Longrightarrow\quad T_j(\alpha)\omega=\omega.
 \label{eq:branch-locality}
\end{equation}
Indeed, a zero population removes the corresponding quantum row and column and all planes with $j\in I$. Every remaining plane has $q_j^{I,a}=0$. The action is also compatible with filtering and with the order of arm operations,
\begin{equation}
 T_{\bm\theta}P_S=P_ST_{\bm\theta},\qquad
 T_i(\alpha)T_j(\beta)=T_j(\beta)T_i(\alpha).
 \label{eq:commutation}
\end{equation}
The first identity follows because a filter either retains or removes an entire plane. The second follows from commutativity of diagonal conjugations and planar rotations.

Equation~\eqref{eq:commutation} implements the commuting-arm condition motivated by relativity of simultaneity \cite{GarnerMullerDahlsten2017}. With preparation in the common past of the arm controls and readout in their common future, every ordering gives the same map and detector probability. The phase settings also leave all which-path probabilities unchanged. Appendix~\ref{app:spatial} constructs compatible regional marginals and commuting absorption instruments, and proves marginal no-signaling for the declared arm operations at every finite order.

Complete filter compatibility has a further consequence. Any linear $T$ commuting with all $P_S$ commutes with their M\"obius combinations, so
\begin{equation}
 T(\im Q_I)\subseteq\im Q_I.
 \label{eq:sector-preservation}
\end{equation}
Such dynamics can rotate a higher-support component but cannot create it from the embedded quantum subspace $\{(\rho,0):\rho\in\Herm(\C^X)\}$. The source states used below are part of the declared preparation set. Appendix~\ref{app:mobius} gives the related linear no-creation statement without assuming a map on the full model.

\section{Interference at every finite order}
\label{sec:main}

Fix $I\subseteq X$ with $m=|I|\ge3$ and $a\in I$. Choose
\begin{equation}
 \omega_{I,a}=(\rho_I,w),\qquad
 \rho_I=\Pi_I/m,\qquad w_{I,a}=(1/m,0),
 \label{eq:witness-state}
\end{equation}
with every other plane zero. This is normalized and satisfies Eq.~\eqref{eq:cone}, since $g_I(\rho_I)=1/m$. Define
\begin{equation}
 e_{I,a}(\rho,w)=\tfrac12\Tr\rho+\tfrac m2(w_{I,a})_x.
 \label{eq:witness-effect}
\end{equation}
Its validity holds on the whole cone, not only on the selected state. Equation~\eqref{eq:amgm-bound} gives
\begin{equation}
 \left|\tfrac m2(w_{I,a})_x\right|\le\tfrac12\Tr\rho,
 \qquad 0\le e_{I,a}\le u_X.
 \label{eq:effect-valid}
\end{equation}
The same bound proves positivity of the complementary outcome $u_X-e_{I,a}$.

After the phases, the $x$ component in Eq.~\eqref{eq:witness-state} is $m^{-1}\cos(q^{I,a}\cdot\bm\theta)$. Every mask omitting a path in $I$ removes it. The complete set of probabilities is
\begin{equation}
 p_S(\bm\theta):=e_{I,a}(P_ST_{\bm\theta}\omega_{I,a})=
 \begin{cases}
 |S|/(2m),&S\subsetneq I,\\[1mm]
 \tfrac12+\tfrac12\cos(q^{I,a}\cdot\bm\theta),&S=I.
 \end{cases}
 \label{eq:mask-probabilities}
\end{equation}
These are joint pass-and-detection probabilities with a common source normalization. The population terms cancel because
\begin{equation}
 \sum_{S\subseteq I}(-1)^{m-|S|}|S|
 =m(1-1)^{m-1}=0\qquad(m\ge2).
 \label{eq:subset-identity}
\end{equation}
Combining Eqs.~\eqref{eq:mask-probabilities} and \eqref{eq:subset-identity}, the measured Sorkin functional is
\begin{equation}
 I_m[e_{I,a},T_{\bm\theta}\omega_{I,a};I]
 =\tfrac12\cos(q^{I,a}\cdot\bm\theta).
 \label{eq:Im-main}
\end{equation}

\begin{theorem}[No universal finite bound]
\label{thm:main}
There exists a permutation-covariant family of finite-dimensional single-system probabilistic models, consistent under path restriction, with exact complex-quantum one- and two-path state and effect spaces, quantum channels on the filtered two-path faces, positive normalization-nonincreasing neutral complemented Boolean slit filters, branch-local commuting arm-phase controls whose restriction to every two-path face is the standard relative-qubit $\U(1)$ action, and common phase as gauge. For every finite $m\ge3$ and every $X$ with $|X|\ge m$, the family has a normalized preparation and an allowed effect satisfying Eq.~\eqref{eq:Im-main}. Consequently, the stated requirements impose no universal finite upper bound on Sorkin interference order.
\end{theorem}
\begin{proof}
The cone properties follow from Eq.~\eqref{eq:cone} and Appendix~\ref{app:cone}; the filter and support properties follow from Propositions~\ref{prop:mobius} and \ref{prop:filters}, together with Eqs.~\eqref{eq:restriction}--\eqref{eq:filtered-channel}. Equations~\eqref{eq:phase-action}--\eqref{eq:commutation} establish the control properties. The state and effect in Eqs.~\eqref{eq:witness-state} and \eqref{eq:witness-effect} yield $I_m(0)=1/2$ by Eq.~\eqref{eq:Im-main}.
\end{proof}

\begin{corollary}[Spatial and ancillary completion]
\label{cor:completion}
The same family admits compatible deterministic regional marginals and commuting arm-phase controls and absorption instruments with marginal no-signaling. It also admits an associative independent-system completion containing all products of local states and the full global quantum state cone, including entangled states. The declared operations remain positive beside every allowed ancilla, and marginal no-signaling for these regions holds with that ancilla retained. The unconditioned detector probabilities are those of Eq.~\eqref{eq:mask-probabilities}. Their alternating sum therefore gives Eq.~\eqref{eq:Im-main} with the same source normalization.
\end{corollary}
\begin{proof}
Propositions~\ref{prop:spatial} and \ref{prop:partition}, together with the regional extension in Appendix~\ref{app:spatial}, establish these properties for the cones of Theorem~\ref{thm:main}. The detector assigns zero response to vacuum, so including absorbed trials leaves the joint pass-and-detection probabilities unchanged.
\end{proof}

Each fixed $N$-path model has maximum order $N$ for these filters. Its dimension is
\begin{equation}
 \dim V_X=N^2+2\sum_{m=3}^N m\binom Nm=N2^N-N^2.
 \label{eq:dimension}
\end{equation}
Unbounded order is a property of the consistent family as $N$ grows. The amplitude $1/2$ is attained by the specified preparation and effect at every order; no optimization over all Sorkin functionals or claim about preparation cost is needed.

\section{Phase characters and path support}
\label{sec:torus}

A continuous finite-dimensional real representation of the compact torus \eqref{eq:control-torus} admits an invariant inner product. Its complexification decomposes into characters
\begin{equation}
 \chi_q(\bm\theta)=e^{iq\cdot\bm\theta},\qquad
 q\in\cX_N:=\{q\in\Z^N:\textstyle\sum_jq_j=0\}.
 \label{eq:character-lattice}
\end{equation}
Integrality follows from $2\pi$ periodicity; zero total charge follows from the common-phase quotient. Conjugate nonzero weights $q,-q$ give real rotation planes, while zero weights give trivial real components. Thus $\cX_N$ is the root lattice of $A_{N-1}$, with no bound on the integer weights imposed by the group itself.

The quantum shadow occupies only the zero weights and roots. Under Eq.~\eqref{eq:phase-action},
\begin{equation}
 \rho_{ij}\longmapsto e^{i(\theta_i-\theta_j)}\rho_{ij},\qquad q=e_i-e_j.
 \label{eq:quantum-roots}
\end{equation}
For $i<j$, the ordered Hermitian basis
\begin{equation*}
 |i\rangle\langle j|+|j\rangle\langle i|,\qquad
 i|i\rangle\langle j|-i|j\rangle\langle i|
\end{equation*}
has coordinates $(\Re\rho_{ij},\Im\rho_{ij})$ and rotates by $\theta_i-\theta_j$ with the convention in Eq.~\eqref{eq:phase-action}. The identification with roots is the usual weight decomposition of diagonal unitary conjugation. Representation-based Fourier constraints on probabilities have also been studied in the broader setting of rotation boxes \cite{AloyEtAl2024}; here the additional structure is the compatible family of slit filters and exact quantum faces.

The weights \eqref{eq:charges} are non-root and have support $I$. For example, marking the third path of a triple gives $q=(1,1,-2)$. The cone makes their action positive without altering any two-path face. More generally, the positivity argument works for any finite selection of integer weights on added planes with zero sum and support contained in their filter label. A family across path sets must use compatible assignments, and permutation covariance must be checked for those assignments. The finite choice \eqref{eq:charges} meets both requirements.

Filter support and character support have different roles. For a filter-compatible branch-local torus action, a weight in $\im Q_I$ can involve only paths in $I$: controls outside $I$ fix the whole face $P_IC_X$, which spans $P_IV_X$ and contains $\im Q_I$. This gives $\supp q\subseteq I$, not equality. In particular, the filter label can contain paths to whose phases that component is insensitive. Our charge assignment \eqref{eq:charges} uses equality to produce a harmonic involving every path in the filter label. Equation~\eqref{eq:sorkin-mobius} defines the Sorkin order independently of this representation choice.

\section{Discussion}
\label{sec:discussion}

Theorem~\ref{thm:main} separates two questions often joined in arguments about interference and locality. Causal ordering constrains how localized controls compose. Sorkin order concerns which irreducible multipath sectors exist. Here all arm controls commute, and they preserve every $\im Q_I$ by Eq.~\eqref{eq:sector-preservation}. Neither statement forces any of those subspaces to vanish. Positivity also leaves them available: the geometric-mean bounds allow nonzero higher-support coordinates, while Eq.~\eqref{eq:effect-valid} supplies a bounded effect that detects them. This is why the arbitrary-order witness survives the simultaneous imposition of quantum pair faces, physical filters, branch locality, and order-independent arm control.

The phase torus does not select the quantum roots by itself. An abelian group can act with arbitrary integer characters, even though its elements always commute. Conversely, restricting the nonzero characters to quantum roots would still leave a gap in a general argument against higher-order interference. One may let the torus act trivially on every additional $W_{I,a}$ in the present cone. The quantum shadow still makes $G_N$ the effective group, all filter and locality properties remain valid, and the same state and effect give the phase-independent value $I_m=1/2$. Higher-order interference is therefore a statement about mask support, not a classification by non-root weights. Our chosen non-root action provides a useful phase-dependent realization of that support.

The three-path case makes the harmonic accessible. Fix $\theta_3=0$ and use $q=(1,1,-2)$. A standard single-pass quantum phase scan has only the zero frequency and
\begin{equation}
 (\pm1,0),\quad(0,\pm1),\quad(1,-1),\quad(-1,1),
 \label{eq:quantum-frequencies}
\end{equation}
whereas Eq.~\eqref{eq:Im-main} has frequencies $(1,1)$ and $(-1,-1)$. Such a scan detects the representation chosen here. Interpreting it experimentally requires the specified phase encoding, fixed filters, and common normalization. Multiparticle and nonlinear quantum protocols, repeated encodings, or changes in the propagation problem can produce additional harmonics without violating quantum theory \cite{PleinertEtAl2020,RozemaEtAl2021,Namdar2023,Sawant2014}.

Hefford's iterated construction gives masked probabilities $p_S=(|S|/d)^\lambda$ for a particular $d$-path experiment, with $\lambda=2^n$ \cite[Sec.~4.2, Eq.~(10)]{HeffordMRes}. At $d=2$, this gives $p_{12}=1$ and $p_1=p_2=2^{-\lambda}$. On a quantum pair with a fixed state $\rho$, effect $E$, and the standard slit filters, $p_i=E_{ii}\rho_{ii}$ and $|E_{21}\rho_{12}|\le\sqrt{p_1p_2}$. Hence $p_{12}\le(\sqrt{p_1}+\sqrt{p_2})^2$, already incompatible with Hefford's statistics at $\lambda=4$. In the present family this inequality holds on every pair, including pairs obtained by restricting a larger interferometer.

The masked effects are fixed as $e\circ P_S$, which removes the freedom in defining restricted experiments highlighted by Lee and Selby \cite{LeeSelby2017}. The construction also clarifies the scope of the two-arm spacetime argument. It retains the complex-qubit phase action on each pair and the commuting-arm requirement of Garner, M\"uller, and Dahlsten, while making no multipath analogue of their global preparation or transitivity assumptions \cite{GarnerMullerDahlsten2017}. In fact, the phase controls cannot prepare the additional sectors from the embedded quantum subspace $\{(\rho,0):\rho\in\Herm(\C^X)\}$. Their availability is specified at the source.

The distinction between quantum faces and quantum transformations on a larger system also matters for signaling arguments. Joshi, Srikanth, and Sinha derive signaling from higher-order interference in a setting that retains quantum Hilbert-space structure and uses two-level unitary operations embedded in the full interferometer \cite{Joshi2016}. Exact quantum path faces alone do not supply that operational extension. Proposition~\ref{prop:monomial} specifies which unitary shadow dynamics extend reversibly to the full cone. Appendix~\ref{app:spatial} supplies spatial marginal no-signaling for the declared instruments and an independent-system completion; neither identifies the enlarged theory with the Hilbert-space premises of that signaling argument.

A principle that links the state space of a union of paths to its smaller faces could close this gap, as the connection between two-slit tomography and absence of third-order interference already suggests \cite{Ududec2011}. For example, if every $V_I$ were linearly generated by its one- and two-path faces, then $Q_I=0$ for $|I|\ge3$, since $Q_I$ annihilates every such face. At a single larger path set, generation by all proper faces only eliminates the top sector and can leave three-path sectors intact. Imposing that property recursively at every path set of size at least three would eliminate all higher sectors. These are algebraic sufficient conditions. A physically motivated local-generation principle would need to justify the relevant spanning property and specify which preparations and controls it concerns.

Interference games give a complementary account of the multipath dependence and its behavior under system composition \cite{HorvatDakic2021}. For binary settings $b_j$, choose $\theta_j=\pi b_j$ for $j\in I\setminus\{a\}$ and $\theta_a=\pi b_a/(m-1)$. Then the full-mask readout in Eq.~\eqref{eq:mask-probabilities} detects even parity with certainty and has zero probability for odd parity. Horvat's recent proposal constrains the mediation of correlations between localized events through closed bi-local completions, with its stated principle formulated for maximal binary generalized interference phenomena \cite{Horvat2026}. It has more content than pairwise order independence, but applying it to the present mask experiments would require a translation between the operational frameworks. We do not identify its notion of event separability with linear generation of path faces.

Barnum et al. exclude higher-order interference under Causality, Purity Preservation, Pure Sharpness, and Purification \cite{BarnumLeeScandoloSelby2017}. Purification fails in the partition completion: a mixed local state with a nonzero extra coordinate cannot be the marginal of a pure state (Lemma~\ref{lem:no-purification}).

These distinctions also set the relativistic scope. Quantum measurement theory and algebraic quantum field theory formulate causal requirements beyond the ordering of a chosen set of controls \cite{Fedida2026,Calderon2024}. Our construction tests that ordering condition together with branch locality and quantum pair faces, and retains its all-order witnesses under the regional and ancillary extension of Corollary~\ref{cor:completion}. It establishes no insufficiency theorem for every form of relativistic locality. Its implication is that a derivation of second-order interference from the listed requirements needs an additional assumption constraining multipath operational structure.

\section{Conclusion}

Commuting arm controls and exact quantum two-path faces allow Sorkin interference at every finite order. In the constructed family, closing a path removes precisely the additional sectors whose support contains that path. Restricting a four-path interferometer to three paths therefore recovers the full three-path model, including its third-order interference. The same cone geometry restricts reversible dynamics. For three or more paths, the unitary conjugations that can act on the quantum shadow of every state through a reversible channel are precisely those generated by path permutations and diagonal phases.

\section*{Data Availability Statement}
No data were created or analyzed in this study.

\begin{acknowledgments}
This study was financed in part by the Coordena\c{c}\~ao de Aperfei\c{c}oamento de Pessoal de N\'ivel Superior -- Brasil (CAPES) -- Finance Code 001.
\end{acknowledgments}

\appendix
\section{M\"obius identities and linear generation}
\label{app:mobius}

For $I\nsubseteq S$, choose $a\in I\setminus S$. In $P_SQ_I$, the terms indexed by $T\subseteq I\setminus\{a\}$ and $T\cup\{a\}$ have opposite signs and identical product with $P_S$, since $S\cap T=S\cap(T\cup\{a\})$. They cancel. If $I\subseteq S$, every term instead satisfies $P_SP_T=P_T$. This proves the first identity in Eq.~\eqref{eq:mobius-products}. It then gives
\begin{equation*}
 Q_JQ_I=\begin{cases}
 Q_I\displaystyle\sum_{I\subseteq S\subseteq J}(-1)^{|J|-|S|},&I\subseteq J,\\
 0,&I\nsubseteq J,
 \end{cases}
 =\delta_{IJ}Q_I.
\end{equation*}
M\"obius inversion on subsets yields $P_S=\sum_{\emptyset\ne I\subseteq S}Q_I$. Taking $S=X$ gives the resolution of the identity and hence the direct sum in Eq.~\eqref{eq:mobius-inversion}. Equation~\eqref{eq:sorkin-mobius} follows by applying $e$ to the defining sum for $Q_I$.

For completeness, suppose $Q_I\ne0$. Since $C_X$ generates $V_X$, there is $\omega\in C_X$ with $Q_I\omega\ne0$; normalize it using strict positivity of $u_X$. The compact-base assumption places $u_X$ in the interior of $C_X^*$. For any linear functional $f$ detecting $Q_I\omega$, sufficiently small $\epsilon>0$ gives $u_X/2\pm\epsilon f\in[0,u_X]$, and at least one of these effects detects it. The converse is immediate. This proves the operational equivalence asserted after Proposition~\ref{prop:mobius}.

If $T$ commutes with every $P_S$, it commutes with their fixed linear combinations $Q_I$, proving Eq.~\eqref{eq:sector-preservation}. There is also a useful statement involving only a quantum domain. Let $|I|\ge3$, let $W$ be any real vector space, and let $F:\Herm(\C^I)\to W$ be linear. If $F$ vanishes on every positive quantum proper path face, then $F=0$. To see this, the diagonal projectors and the projectors onto
\begin{equation*}
 (|i\rangle\pm|j\rangle)/\sqrt2,\qquad
 (|i\rangle\pm i|j\rangle)/\sqrt2
\end{equation*}
all lie in one- or two-path faces. Their real linear span is $\Herm(\C^I)$, including both Hermitian off-diagonal matrix directions. Linearity therefore forces $F$ to vanish everywhere. Individual off-diagonal basis operators are not positive states; it is their expression as differences of face states that establishes the spanning argument.

\section{Cone geometry}
\label{app:cone}

For strictly positive $x$, the geometric mean $G_m(x)=(\prod_rx_r)^{1/m}$ obeys
\begin{equation*}
 v^{\mathsf T}\nabla^2G_m(x)v
 =\frac{G_m(x)}{m^2}
 \left[\left(\sum_r\frac{v_r}{x_r}\right)^2
       -m\sum_r\frac{v_r^2}{x_r^2}\right]\le0.
\end{equation*}
Cauchy--Schwarz proves the inequality, and continuity extends concavity to the nonnegative orthant. Positive homogeneity is immediate. For $\omega,\omega'\in C_X$ and $0\le t\le1$,
\begin{align*}
 \|tw_{I,a}+(1-t)w'_{I,a}\|_2
 &\le t\|w_{I,a}\|_2+(1-t)\|w'_{I,a}\|_2\\
 &\le tg_I(\rho)+(1-t)g_I(\rho')\\
 &\le g_I(t\rho+(1-t)\rho').
\end{align*}
Together with matrix positivity and homogeneity, this proves that Eq.~\eqref{eq:cone} defines a convex cone.

Closedness follows from continuity. If both $(\rho,w)$ and $-(\rho,w)$ lie in the cone, then $\rho=0$ by matrix positivity, and every $w_{I,a}=0$ by its norm bound. The cone is pointed. At $(c\mathbb I,0)$, $c>0$, the matrix is positive definite and all plane bounds are strict, giving an interior point and hence a generating cone. Finally, $\Tr\rho=0$ implies $\rho=w=0$. On $\Tr\rho=1$, the matrix block is compact and every extra coordinate is bounded by Eq.~\eqref{eq:amgm-bound}; closedness then gives a compact normalized base.

\section{Dual positivity and filter complementarity}
\label{app:filters}

Write a real linear functional as
\begin{equation}
 \varphi(\rho,w)=\Tr(A\rho)+\sum_{I,a}c_{I,a}\cdot w_{I,a},
 \quad A\in\Herm(\C^X),\quad c_{I,a}\in\R^2.
 \label{eq:dual-functional}
\end{equation}
Independence of the plane bounds gives an exact dual criterion,
\begin{equation}
 \varphi\in C_X^*\quad\Longleftrightarrow\quad
 \Tr(A\rho)\ge\sum_{I,a}\|c_{I,a}\|_2g_I(\rho)
 \quad\text{for every }\rho\succeq0.
 \label{eq:dual-criterion}
\end{equation}
Indeed, for fixed $\rho$, each term is minimized independently at a plane vector opposite to $c_{I,a}$. In particular, positivity requires $A\succeq0$, though that condition alone is not sufficient when plane coefficients are present.

To prove the primal relation in Eq.~\eqref{eq:complementarity}, let $P_{S^c}\omega=0$ for $\omega\in C_X$. The principal block $\Pi_{S^c}\rho\Pi_{S^c}$ vanishes. Matrix positivity removes its connecting rows and columns, and Eq.~\eqref{eq:cone} removes every plane meeting $S^c$. Thus $\omega=P_S\omega$. The reverse implication follows from $P_{S^c}P_S=0$.

For the dual relation, assume $\varphi\in C_X^*$ and $P_{S^c}^*\varphi=0$. Setting $w=0$ gives $A\succeq0$. Its $S^c\times S^c$ block vanishes, hence $A$ is supported on $S$. The kernel condition also gives $c_{I,a}=0$ whenever $I\subseteq S^c$.

Suppose a remaining nonzero coefficient has $I$ meeting both $S$ and $S^c$. Set $m=|I|$ and $r=|I\cap S|$, so $0<r<m$. Choose a diagonal $\rho$ with entries $\epsilon$ on $I\cap S$, entries $1$ on $I\cap S^c$, and zero elsewhere. Choose just one nonzero plane,
\begin{equation*}
 w_{I,a}=-\epsilon^{r/m}\frac{c_{I,a}}{\|c_{I,a}\|_2}.
\end{equation*}
This lies in $C_X$, since $g_I(\rho)=\epsilon^{r/m}$. But
\begin{equation*}
 \varphi(\rho,w)
 =\epsilon\sum_{i\in I\cap S}A_{ii}
   -\|c_{I,a}\|_2\epsilon^{r/m}<0
\end{equation*}
for sufficiently small $\epsilon>0$, contradicting positivity. Thus every crossing coefficient vanishes. All surviving terms are supported on $S$, so $\varphi=P_S^*\varphi$ and $\ker_+P_{S^c}^*\subseteq\im_+P_S^*$. The reverse inclusion again follows from the Boolean law. The cases $S=\varnothing,X$ are immediate.

\section{Quantum face dynamics and reversible extensions}
\label{app:lifts}

\begin{proof}[Proof of Proposition~\ref{prop:monomial}]
For a unit vector $\psi$, let $\mathcal F_\psi$ be the set of states with shadow $|\psi\rangle\langle\psi|$. By Eq.~\eqref{eq:cone}, a disk in this fiber has positive radius exactly when its label $I$ lies in the support of $\psi$. Since the smallest labels have three paths, $\mathcal F_\psi$ is a singleton exactly when $\psi$ has at most two nonzero path amplitudes.

A reversible $T$ with the stipulated shadow maps $\mathcal F_\psi$ bijectively onto $\mathcal F_{U\psi}$: the shadow of any preimage of a state in $\mathcal F_{U\psi}$ is $|\psi\rangle\langle\psi|$. Thus $U$ preserves in both directions the union of the coordinate planes $L_{ij}=\operatorname{span}\{|i\rangle,|j\rangle\}$, $i\ne j$. Its maximal linear subspaces are precisely the $L_{ij}$, since a complex vector space cannot be covered by finitely many proper linear subspaces. Hence $U$ permutes these planes. For distinct $i,j,k$, the intersection $L_{ij}\cap L_{ik}$ is the $i$th coordinate line. Its image is a one-dimensional intersection of coordinate planes and therefore another coordinate line. Unitarity now gives a permutation of the basis vectors up to phases. Conversely, each path permutation and each diagonal phase has a reversible action on the full cone by the relabellings of Sec.~\ref{sec:twopath} and Eq.~\eqref{eq:phase-action}. Their products realize every monomial unitary.
\end{proof}

A rank-one shadow with at least three occupied paths also illustrates why the embedded quantum state space is not a face: the state with that shadow and $w=0$ is the midpoint of two states with opposite nonzero plane coordinates.

\section{Spatial marginals, absorption, and independent ancillary systems}
\label{app:spatial}

\subsection{Regional marginals and arm controls}

Adjoin a classical vacuum to each path model:
\begin{equation}
 \widetilde C_X=\R_+\oplus C_X,\qquad
 z=(v_0,\omega),\qquad \widetilde u_X(z)=v_0+u_X(\omega).
 \label{eq:vacuumextension}
\end{equation}
The vacuum is an absence flag, not an additional interferometer path. For $B\subseteq X$, define the deterministic regional marginal
\begin{equation}
 \mathcal R_B^X(v_0,\omega)=
 \left(v_0+\sum_{j\notin B}z_j(\omega),\ r_B^X\omega\right).
 \label{eq:regionalmarginal}
\end{equation}
The compression $r_B^X$ retains every higher-support coordinate contained in $B$. For $B=\varnothing$ only the vacuum component remains. Positivity follows from that of compression; the path measurement gives normalization. Direct substitution yields
\begin{equation}
 \mathcal R_A^B\mathcal R_B^X=\mathcal R_A^X
 \qquad(A\subseteq B\subseteq X).
 \label{eq:regionalconsistency}
\end{equation}
Every regional effect $e_B\in[0,\widetilde u_B]$ is represented globally by $e_B\mathcal R_B^X$.

An arm phase with setting $\alpha$ acts as $\mathcal F_i(\alpha)(v_0,\omega)=(v_0,T_i(\alpha)\omega)$. Define the two branches of an absorber in arm $i$ by
\begin{equation}
 \mathcal B_i^0(v_0,\omega)=(v_0,P_{X\setminus\{i\}}\omega),\qquad
 \mathcal B_i^1(v_0,\omega)=(z_i(\omega),0).
 \label{eq:allorderabsorber}
\end{equation}
The maps are positive and their sum is deterministic. Vacuum passes subsequent absorbers and cannot be absorbed twice. Thus, for distinct $i,j$, all cross-arm pairs of phase and absorber-branch maps commute, including $\mathcal B_i^1\mathcal B_j^1=0$. Moreover,
\begin{equation}
 \mathcal R_B^X\mathcal F_i(\alpha)=\mathcal R_B^X,\qquad
 \mathcal R_B^X(\mathcal B_i^0+\mathcal B_i^1)=\mathcal R_B^X
 \quad(i\notin B).
 \label{eq:allordernosignal}
\end{equation}
For the first identity, every retained coordinate has zero charge outside $B$. For the second, absorption transfers the external population to the regional vacuum without changing any coordinate supported in $B$. The identities hold on the full vector space.

\begin{proposition}[Spatial all-order realization]
\label{prop:spatial}
For every finite $X$, the original model admits compatible regional marginals and independently controlled, mutually commuting phase controls and absorption instruments satisfying Eq.~\eqref{eq:allordernosignal}. Every witness in Theorem~\ref{thm:main} survives this extension with unchanged normalization and amplitude. The experiment admits a Poincar\'e-covariant family of spacetime placements and predictions independent of the foliation ordering the spacelike arm controls.
\end{proposition}
\begin{proof}
The map identities above prove positivity, determinism, compatibility, and marginal no-signaling, also under mixtures and sequential composition of unconditioned controls on arms outside the retained region. Use the preparation $(0,\omega_{I,a})$ and readout effect $\widetilde e_{I,a}(v_0,\omega)=e_{I,a}(\omega)$. The joint pass branch of the absorbers closing the arms in $X\setminus S$ is $(0,P_S\omega)$ by the Boolean law. Absorbed branches give vacuum and have zero readout response. Consequently the unconditioned detector probability also equals $e_{I,a}(P_ST_{\bm\theta}\omega_{I,a})$; no postselection on survival is needed.

Choose finitely many arm-control events spacelike separated from one another, with preparation in their common past and readout in their common future. Attach the above instruments to those events. Any two linear extensions of this causal event order differ by swaps of incomparable events; their instruments commute branchwise, so all joint outcome probabilities agree. Push the events and the apparatus forward under a proper orthochronous Poincar\'e transformation, transporting the path labels and scalar settings with the apparatus. This defines a covariant family with identical outcome probabilities, without selecting a preferred order for spacelike events.
\end{proof}

\subsection{Independent systems and the minimal completion}

An independent-system completion can also be supplied without changing the single-system cones or effects. For finitely many independent path systems $A_1,\ldots,A_k$, take the real tensor-product space and the minimal cone
\begin{equation}
 C_{A_1\cdots A_k}^{\min}
 =\operatorname{cone}\{x_1\otimes\cdots\otimes x_k:x_j\in\widetilde C_{A_j}\},
 \qquad u_{A_1\cdots A_k}=\bigotimes_j\widetilde u_{A_j}.
 \label{eq:mincompletion}
\end{equation}
Its normalized base is the convex hull of a compact set of normalized product states, hence is compact. We use the full dual effect interval at each composite. Local effects and discards are positive; the cone is generating and pointed. Every declared local positive map remains positive beside arbitrary such ancillas: apply it termwise to product generators. Local deterministic maps leave every complementary marginal unchanged. The same termwise argument tensors Eq.~\eqref{eq:allordernosignal} with external ancillas. Spatial regions of a single interferometer are described by Eq.~\eqref{eq:regionalmarginal}, not identified with independent systems in Eq.~\eqref{eq:mincompletion}.

\subsection{A completion with quantum entanglement}

A completion containing the full quantum positive-semidefinite cone, including entangled states, is obtained as follows. For the unextended path systems $A_j$ with path sets $X_j$, embed each single-system quantum shadow by $\rho\mapsto(\rho,0)$. Write $[k]=\{1,\ldots,k\}$ and let $\operatorname{Part}([k])$ denote its set of partitions. We use $\Herm_+(\mathcal H)=\{\rho\in\Herm(\mathcal H):\rho\succeq0\}$ for the quantum positive-semidefinite cone. For a nonempty set $J\subseteq[k]$ of system labels define
\begin{equation}
 K_J=\begin{cases}
 C_{X_j},&J=\{j\},\\
 \Herm_+(\bigotimes_{j\in J}\C^{X_j}),&|J|\ge2,
 \end{cases}\qquad
 C_{[k]}^{\rm part}=\sum_{\mathfrak p\in\operatorname{Part}([k])}
 \bigotimes_{J\in\mathfrak p}^{\min}K_J.
 \label{eq:allorderpartition}
\end{equation}
Here $\bigotimes^{\min}$ denotes the minimal cone tensor product, generated by tensors of positive elements of the factor cones, as in Eq.~\eqref{eq:mincompletion}. Each partition groups some systems into joint quantum blocks and leaves others as post-quantum singletons. The sum is the cone generated by all these choices: quantum entanglement within a block can coexist with extra coordinates on independent singleton factors. The quantum blocks are embedded in the all-quantum tensor subspace. The deterministic effect is $\bigotimes_{j=1}^k u_{X_j}$, and composite effects form its full dual interval. Associativity refers to the canonical regrouping of the labelled systems and their products. This generalizes the partition construction used for the tripath carrier model in the companion manuscript \cite{CompanionCausal} to the present restriction-consistent all-order cones.

\begin{proposition}[Entangled-quantum independent-system completion]
\label{prop:partition}
The cones in Eq.~\eqref{eq:allorderpartition} are closed, pointed, and generating, have compact normalized bases, and admit associative positive products and discards. They include all products of the original local states and the full global quantum state cone, including entangled states. The declared local phase controls, path permutations, filters, filtered quantum instruments, and effects remain positive beside every ancilla in this completion. Hence their deterministic local operations obey marginal no-signaling.
\end{proposition}
\begin{proof}
Each partition has a compact normalized product base. The normalized base of the finite sum is the convex hull of their union, hence compact. Every normalized generator has deterministic weight one, and so does every convex combination. The compact base therefore excludes zero; its cone is closed and pointed. The discrete partition spans the tensor-product space. The one-block partition contains the full quantum positive-semidefinite cone, including entangled states.

Products concatenate partitions. Discarding on a singleton applies its deterministic effect; on a quantum block it takes a partial trace. If only one system remains after tracing a quantum block, its quantum state is an allowed zero-extra-coordinate singleton state. Thus discarding is positive and associative. On a singleton block all declared local operations are positive by the original construction. On a larger quantum block, phases and permutations act unitarily, and filters and filtered quantum operations act by ordinary completely positive maps. No such map creates extra coordinates from a zero-extra-coordinate input. Every local effect restricts to a positive quantum effect on that block, so its conditional remainder is positive. These alternatives exhaust the partition generators. Replacement preparations are also stable: a conditional positive remainder is tensored with the prepared singleton state. Closure under sequential composition and randomization preserves these properties. Finally, the tensor identity $u_{X_j}L_j=u_{X_j}$ proves invariance of complementary independent-system marginals for each declared deterministic map $L_j$.
\end{proof}

Joint effects on a group of systems are also stable beside the remaining systems. On a partition generator, fix the measured singleton factors. The joint effect then restricts to a positive quantum effect on the measured portions of the quantum blocks. Conditioning leaves a positive quantum state on their remaining portions, which may be grouped into one allowed quantum block, tensored with the unmeasured singleton factors. This proves positivity for the full composite effect interval, including measurements that correlate initially separate quantum blocks.

\subsection{Regional maps beside entangled ancillas}

Classical vacuum flags are adjoined by direct sums over the sets of occupied systems. A vacuum factor is one-dimensional; the occupied factors carry the partition cones above. This gives exactly $\widetilde C_X$ for one system and preserves the product and discard rules.

The action of a regional marginal on an entangled quantum block must retain its conditional ancillary state. Let $A$ denote the other systems in such a block, let $\rho_{X_jA}$ be its positive quantum state, and let $\jmath_B:\C^B\hookrightarrow\C^{X_j}$ be the Hilbert-space inclusion. Write $\Pi_{B^c}=\mathbb I_{X_j}-\Pi_B$. The extension of $\mathcal R_B^{X_j}$ has two occupied/vacuum output sectors:
\begin{align}
 \rho_{BA}^{\mathrm{occ}}
 &= (\jmath_B^\dagger\otimes\mathbb I_A)\rho_{X_jA}
       (\jmath_B\otimes\mathbb I_A),\label{eq:regional-quantum-occupied}\\
 \rho_A^{\mathrm{vac}}
 &=\Tr_{X_j}\!\left[(\Pi_{B^c}\otimes\mathbb I_A)
       \rho_{X_jA}(\Pi_{B^c}\otimes\mathbb I_A)\right].
 \label{eq:regional-quantum-vacuum}
\end{align}
Both branches are completely positive and their traces sum to $\Tr\rho_{X_jA}$. Their ancillary marginals sum to $\Tr_{X_j}\rho_{X_jA}$. In particular, the vacuum branch retains the ancillary state conditioned on the carrier being outside $B$, rather than replacing it by a fixed state. On a pre-existing vacuum sector the ancilla is unchanged. On a singleton block, Eq.~\eqref{eq:regionalmarginal} applies directly.

The absorber has the same form: its pass branch compresses to $X_j\setminus\{i\}$, embedded back into $X_j$, and its absorption branch transfers the $i$-conditioned ancillary state to the vacuum sector. These maps take every partition generator into an allowed output cone. They are precisely the linear extensions of the original single-system maps. Hence the identities in Eq.~\eqref{eq:allordernosignal}, as well as the branchwise cross-arm commutation identities, hold with the identity on an arbitrary allowed external ancilla. Ancilla stability here applies to the declared operations; positivity of an arbitrary single-system map alone does not establish its admissibility on this composite. Regional marginals within one interferometer remain distinct from tensor-factor marginals of independent systems.

\subsection{Purification in the entangled-quantum completion}

\begin{lemma}[Failure of Purification]
\label{lem:no-purification}
For $|X|\ge3$, any mixed normalized local state with a nonzero extra coordinate has no purification in the partition completion, including its classical vacuum extension.
\end{lemma}
\begin{proof}
The normalized composite base is the convex hull of the compact union of normalized partition-product generators. Every extreme point therefore belongs to that union. Its factors must be pure within their respective blocks, since a nontrivial decomposition of a factor would decompose the global state. For a selected system, a partition generator has only two possibilities: the system is a singleton, in which case its marginal is pure, or it belongs to a larger quantum block, in which case its marginal has zero extra coordinates. Neither possibility yields a mixed marginal with a nonzero extra coordinate. Such local states exist: take $\rho=\mathbb I_X/|X|$, one plane $w_{I,a}=(t,0)$ with $0<t<1/|X|$, and every other plane zero. This is an interior normalized state and is therefore mixed. A pure state in a classical direct sum lies in a single occupied-system sector, so adding vacuum flags does not change the argument.
\end{proof}

\end{document}